# Nernst Collapse and Finite Thermopower in the Bose Metal

**Authors & Affiliations**

Dong Qiu[1†*], Qi Feng[2†], Yudian Yao[1†], Tianjie Zhou[3], Yehao Guo[1], Huiqin Ma[1], Yuqing Liu[1], Yang Wang[1], Peng Li[1], Junxi Duan[2*], Haiwen Liu[3*], Chao Yang[1*], Chandra M. Varma[4,5], Yanrong Li[1]

[1] *State Key Laboratory of Electronic Thin Films and Integrated Devices, University of Electronic Science and Technology of China, Chengdu, China*

[2] *Key Laboratory of Advanced Optoelectronic Quantum Architecture and Measurement (MOE), School of Physics, Beijing Institute of Technology, Beijing, China*

[3] *Center for Advanced Quantum Studies, Department of Physics, Beijing Normal University, Beijing, China*

[4] *Department of Physics, University of California, Berkeley, CA 94720, USA — Visiting Scholar*

[5] *Department of Physics, University of California, Riverside, CA 92521, USA — Emeritus*

[†] These authors contributed equally: Dong Qiu, Qi Feng, Yudian Yao

[*] Corresponding author: dongqiu@std.uestc.edu.cn, junxi.duan@bit.edu.cn, haiwen.liu@bnu.edu.cn, chaoyang@uestc.edu.cn.

## Abstract

The Bose metal, in which Cooper pairs diffuse without long-range phase coherence, defies the expectation that bosons either condense or localize at zero temperature. However, the responsible decoherence channel remains unresolved because multiple coexisting low-energy excitations can contribute to metallicity. Here we isolate this channel through thermoelectric measurements on nanopatterned $YBa_2Cu_3O_{6.9}$ films. Across a broad range of normal-state resistance ($R_{\mathrm{N}}$) and magnetic fields ($B_{\perp}$), the Nernst signal collapses upon cooling, breaking the vortex-dominated Nernst-magnetoresistance scaling observed at higher temperatures. The complete transport fingerprint—finite longitudinal resistance and thermopower but vanishing Hall and Nernst responses—consistently rules out mobile vortices, amplitude fluctuations, and pair breaking as the dominant decoherence channel, and instead support phase decoherence in Bose metal driven by quantum phase slips, known as instantons.

# Introduction

Decoherence in superconducting systems limits quantum device performance[1] and remains central to understanding the pseudogap[2] and anomalous metallicity[3] near quantum criticality. The discovery of a Bose metal near the superconductor–insulator transition[4-7] provides an opportunity to investigate decoherence in a state where Cooper pairs survive the loss of long-range phase coherence[8-10]. In dissipative quantum models, coupling to uncontrolled environments opens channels through which phase information is irreversibly lost[11-13]. In superconductors, one consequence of such coupling is the quantum phase slip—a local tunneling event of the superconducting phase in imaginary time[2, 11, 14], described as a form of instantons called warps[2-4]. Such events have been proposed as microscopic decoherence processes and invoked in theories of the anomalous metal at superconducting-insulator transition[3], and two-level-system defects in qubits[1]. Their experimental identification, however, remains challenging because multiple coexisting low-energy excitations can contribute to the resistive response.

These channels differ in how they transport charge and entropy. For spatially propagating excitations such as quasiparticles, fluctuating Cooper pairs and mobile vortices, electrical transport is generally accompanied by entropy transport, linking resistance to thermoelectric response[15, 16]. In particular, a moving vortex generates a longitudinal voltage while transporting vortex entropy across the sample, directly linking the vortex-induced resistance to the Nernst response through the vortex transport entropy[17, 18] (Fig. 1a). An instanton is fundamentally different: as a local temporal phase slip[2], it can generate a longitudinal electrical response, while the associated entropy relaxes locally into the coupled dissipative environment rather than being transported across the sample. Electrical and thermoelectric transport therefore need not remain locked together in an instanton-dominated regime, allowing finite resistance to coexist with a strongly suppressed Nernst response. This contrast provides an experimental route to distinguish local temporal phase slips from spatially propagating vortices and fluctuating Cooper pairs, for which a finite Nernst response is expected[15] (Fig. 1a).

Here, we combine electrical and thermoelectric transport to constrain the low-energy excitations across the superconductor–anomalous metal–insulator transition in nanopatterned $YBa_2Cu_3O_{6.9}$ (YBCO). Our central observation is a broad resistive regime in which the Nernst signal falls below 10 nV/K while charge-2e magnetoresistance oscillations persist. At higher temperatures, the Nernst response scales with magnetoresistance as expected for mobile vortices; upon cooling, this scaling collapses while resistance remains finite. The Nernst collapse persists across a broad parameter space of temperature $T$, magnetic field $B$, and normal state resistance $R_{\mathrm{N}}$, ruling out transport controlled by mobile vortices and fluctuating Cooper pairs. Importantly, the coexistence of vanishing Hall and Nernst responses with a finite Seebeck signal further excludes exact particle-hole symmetry as the origin of the transverse response collapse, placing an additional constraint on the low-energy excitations. Together, these findings support proliferating instantons as a phase decoherence mechanism in the Bose metal regime near superconductor-insulator transition.

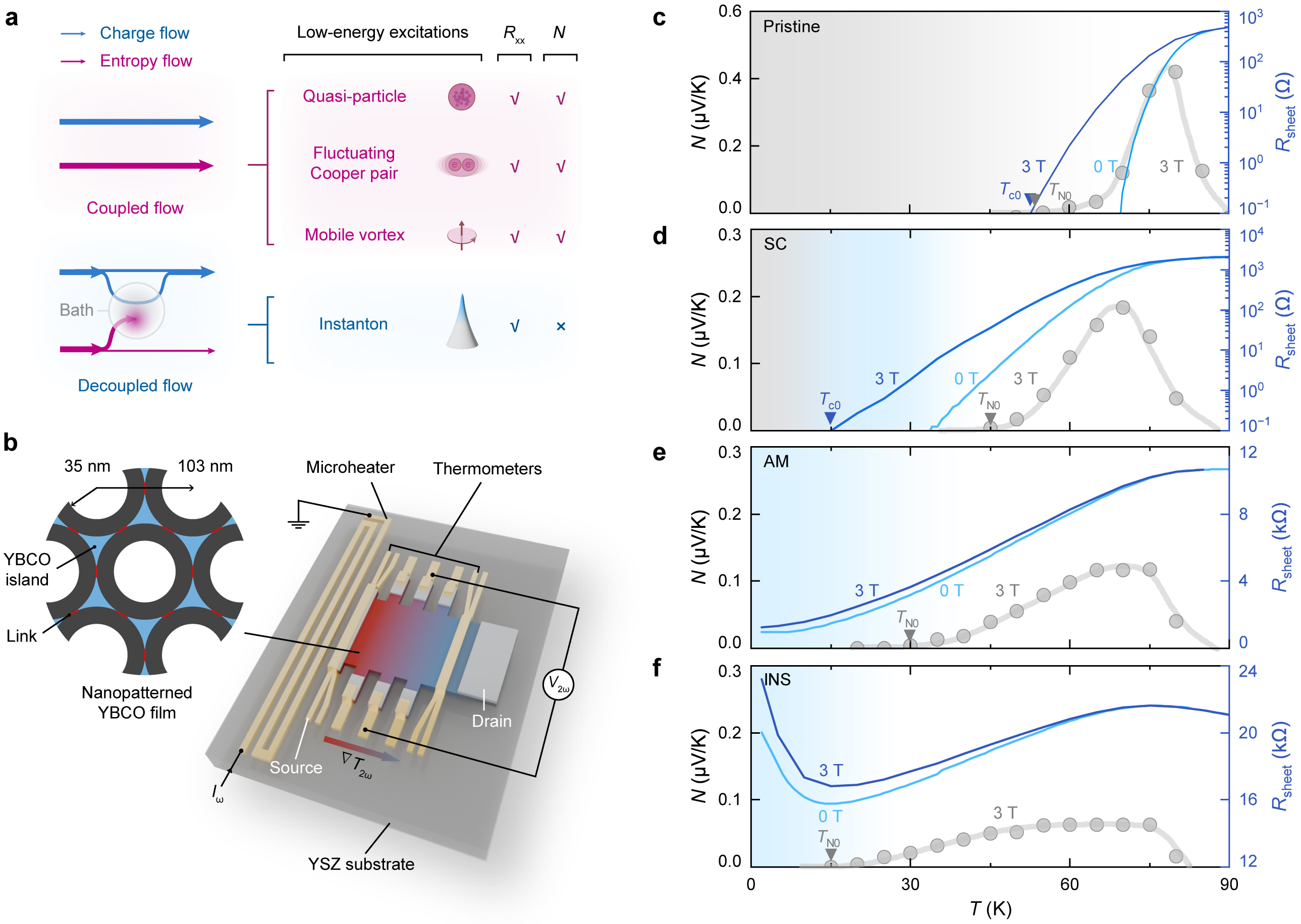

**Fig. 1. Nernst collapse across the superconducting quantum phase transition. a,** Schematics of charge and entropy flow. Top: spatially propagating excitation (quasiparticle, fluctuating Cooper pair, mobile vortex) link the longitudinal resistance $R_{\mathrm{xx}}$ to Nernst signal $N$. Bottom: Instanton-dominated regime in which $R_{\mathrm{xx}}$ and $N$ decouples. Entropy leaks locally into the dissipative bath (grey circle, with pink shading denoting dissipation), suppressing the $N$ while allowing finite $R_{\mathrm{xx}}$. **b,** Illustration of the nanopatterned YBCO device used for thermoelectricity and electric transport measurements. **c-f**, Temperature dependence of the Nernst signal $N(T)$ and sheet resistance $R_{\mathrm{sheet}}(T)$ for a series of samples: pristine (**c**), SC (**d**), AM (**e**), INS (**f**), respectively. Blue solid lines show the $R_{\mathrm{sheet}}(T)$ measured at $B$=0 T (light blue line) and 3 T (dark blue line). Grey dots indicate $N(T)$ measured at $B$=3 T. $T_{\mathrm{N0}}$ marks the temperature where $N$ drops below 10 nV/K. Grey shading denotes the superconducting state. Blue shading highlights the resistive state between $T_{\mathrm{c0}}$ and $T_{\mathrm{N0}}$ at $B$=3 T.

## Nernst collapse across superconductor-insulator transition

Our study employed optimally-doped $YBa_2Cu_3O_{6.9}$ (YBCO) films that were nanopatterned using reactive ion etching (RIE) through a nano-porous mask with a triangular hole array[6, 7] (see Methods and Supplementary Fig. S1 for device fabrication details). Ion bombardment during etching created damaged sidewalls around the pores while preserving the superconductivity of the intact 'islands'. This process created a hexagonal array of superconducting islands interconnected by weak links (Fig. 1b). Varying the etching dose tunes the link resistance and hence the normal-state sheet resistance $R_{\mathrm{N}}$ without appreciably shifting the superconducting onset temperature $T_{\mathrm{c}}^{\mathrm{onset}}$. The resulting nanopatterned YBCO devices span a broad range of $R_{\mathrm{N}}$ (Supplementary Fig. S2a-2c), driving the system across a superconducting quantum phase transition with three ground states: a superconducting state (SC) where $R_{\mathrm{sheet}}$ vanishes at a finite temperature; an anomalous metallic state (AM) characterized by a finite $R_{\mathrm{sheet}}$ at $T$=2 K; and an insulating state (INS), where $R_{\mathrm{sheet}}$ diverges as temperature approaches zero.

We measured electrical transport and thermoelectricity on the same device using a single-heater, two-thermometer configuration[19, 20](Fig. 1b; see Methods for detailed measurement set-up). An alternating current applied to the microheater generates an alternating temperature gradient $\nabla T_{\mathrm{x}}$ across the substrate. To minimize interfacial thermal resistance and ensure accurate measurement of the film’s temperature gradient, we calibrated the temperature using gold thermometers deposited directly onto the nanopatterned film. The Nernst signal, defined as $N = E_{\mathrm{y}}/\nabla T_{\mathrm{x}}$, was extracted by applying $\nabla T_{\mathrm{x}}$ longitudinally while detecting the transverse voltage $V_{\mathrm{y}} = E_{\mathrm{y}}d_{\mathrm{y}}$ under a perpendicular magnetic field (where the $d_{\mathrm{y}}$ is the distance between the transverse silver contacts). Optimization of contact resistance and implementation of noise filtering were used to minimize spurious transverse voltage signal, including contamination from the longitudinal signal contribution.

The central observation of this study is the collapse of the Nernst signal within the resistive state across the $R_{\mathrm{N}}$-tuned superconducting-insulator transition. In pristine YBCO at $B$=3 T, $N$ increases on cooling, reaches a maximum and falls below resolution at the zero-resistance temperature ($T_{\mathrm{c0},B=3\mathrm{T}}$), as expected for the vortex response of the mixed state[21](Fig. 1c). A qualitatively different response emerges in the nanopatterned films. In a superconducting nanopatterned sample (SC, Fig. 1d), the Nernst signal drops below the experimental resolution (10 nV/K) at $T_{\mathrm{N0}}$, approximately 20 K above $T_{\mathrm{c0},B=3\mathrm{T}}$, leaving an extended regime with finite resistance but no detectable Nernst response. For samples tuned to anomalous metallic (AM, Fig. 1e) and insulating (INS, Fig. 1f) ground states, this Nernst collapsed resistive states persists down to the lowest measurable temperature. Increasing the applied thermal gradient by a factor of three does not reveal a finite signal, and an independent DC measurement reproduces the same phenomenon below approximately 25 K (Methods and Supplementary Fig. S3g). These control experiments show that the Nernst collapse is robust against the measurement protocol and is not caused by insufficient voltage sensitivity.

A Nernst-collapsed resistive state is further characterized by signatures of persistent charge-2e transport. First, the magnetoresistance exhibits oscillations with a constant period $B_0 \approx$ 0.225 T (Supplementary Fig. S2d). This period corresponds to one superconducting flux quantum, $h/2e$, per unit cell of the array (area

S=9200 $nm^2$). These $h/2e$ oscillations demonstrate persistent superconducting fluctuations and a substantial charge-2e transport in this resistive regime[6, 22]. Second, the Hall coefficient also vanishes at a temperature slightly higher than $T_{\mathrm{N0}}$ (Fig. 2a, Supplementary Fig. S4). Because the Hall angle ($\tan \theta_{\mathrm{H}}$) is zero, the classical Sondheimer cancellation mechanism cannot account for the vanishing Nernst signal[23]. Taken together, these observations distinguish the Nernst collapse below the $T_{\mathrm{N0}}$ from that observed in conventional metals where quasiparticle conducts.

Resistive states with charge-2e signatures and a suppressed Hall response have been reported in zero-temperature anomalous metal[4-6] and finite-temperature failed superconductors[4, 7]. They are commonly discussed as Bose metals, in which Cooper pairs survive but global phase coherence is lost[8-10]. Since the $T_{\mathrm{N0}}$ is lower than the onset temperatures for both the $h/2e$ oscillations and the zero-Hall signal, the resistive state retains its bosonic signatures after the Nernst response has collapsed. We hereafter adopt the term—Bose metal—to denote this phase fluctuating resistive state featured with a vanishing Nernst signal.

## Breakdown of vortex scaling

We next mapped the resistance and thermoelectric response of sample AM over the $B$-$T$ plane. Throughout the measured temperature range, the sheet resistance $R_{\mathrm{sheet}}(B)$ increase with magnetic field (Fig. 2b). By contrast, the Nernst signal $N(B)$ changes character upon cooling (Fig. 2c). Above $T_{\mathrm{c}}^{\mathrm{onset}}$, hole carriers produce a negative Nernst signal. Below $T_{\mathrm{c}}^{\mathrm{onset}}$, the Nernst signal becomes positive and gradually evolves from a 'tilted hill' field profile—characteristic of mobile Abrikosov vortices[24, 25] and fluctuating Cooper pairs[17, 26]—to an approximately linear field dependence. Below 65 K, the slope of the $B$-linear Nernst signal decreases with cooling, and $N(B)$ ultimately falls below 10 nV/K across the full field range ($|B| \leq 9$ T) at approximately 25 K. However, the Seebeck signal $S(B)$ remains finite below the $T_{\mathrm{N0}}$ (Fig. 2d), while its $B$-linear slope decreases upon cooling.

For vortex motion, friction impedes both charge and entropy flow, thereby quantitatively linking the Nernst signal to the magnetoresistance through vortex transport entropy $S_{\mathrm{v}} = \Phi_0 N/\rho$, where $\rho$ is the mobile vortex-induced longitudinal resistivity and $\Phi_0$ is the superconducting flux quantum[18]. We therefore evaluate the ratio $\Phi_0 N/\Delta R_{\mathrm{sheet}}$. At high fields, this ratio saturates at a value one to two orders of magnitude below the Boltzmann constant, $k_B$ (Fig. 2e), comparable in scale to reported vortex transport entropy[15]. Its temperature dependence shows a peak at high temperatures followed by a rapid collapse below $T_{\mathrm{N0}}$ (Fig. 2f). Therefore, the observed scaling relation, $N \propto \Delta R_{\mathrm{sheet}}$, at high temperatures ($T > T_{\mathrm{N0}}$) identify a regime in which mobile vortices account for both the Nernst signal and magnetoresistance. Conversely, the disappearance of this scaling at low temperatures ($T < T_{\mathrm{N0}}$) demonstrates that vortex-dominated transport no longer dominates in the Bose-metal regime. The Bose metal is thus characterized by the finite longitudinal ($R_{\mathrm{xx}},\ S$) but vanishing transverse transport responses ($R_{\mathrm{xy}},\ N$).

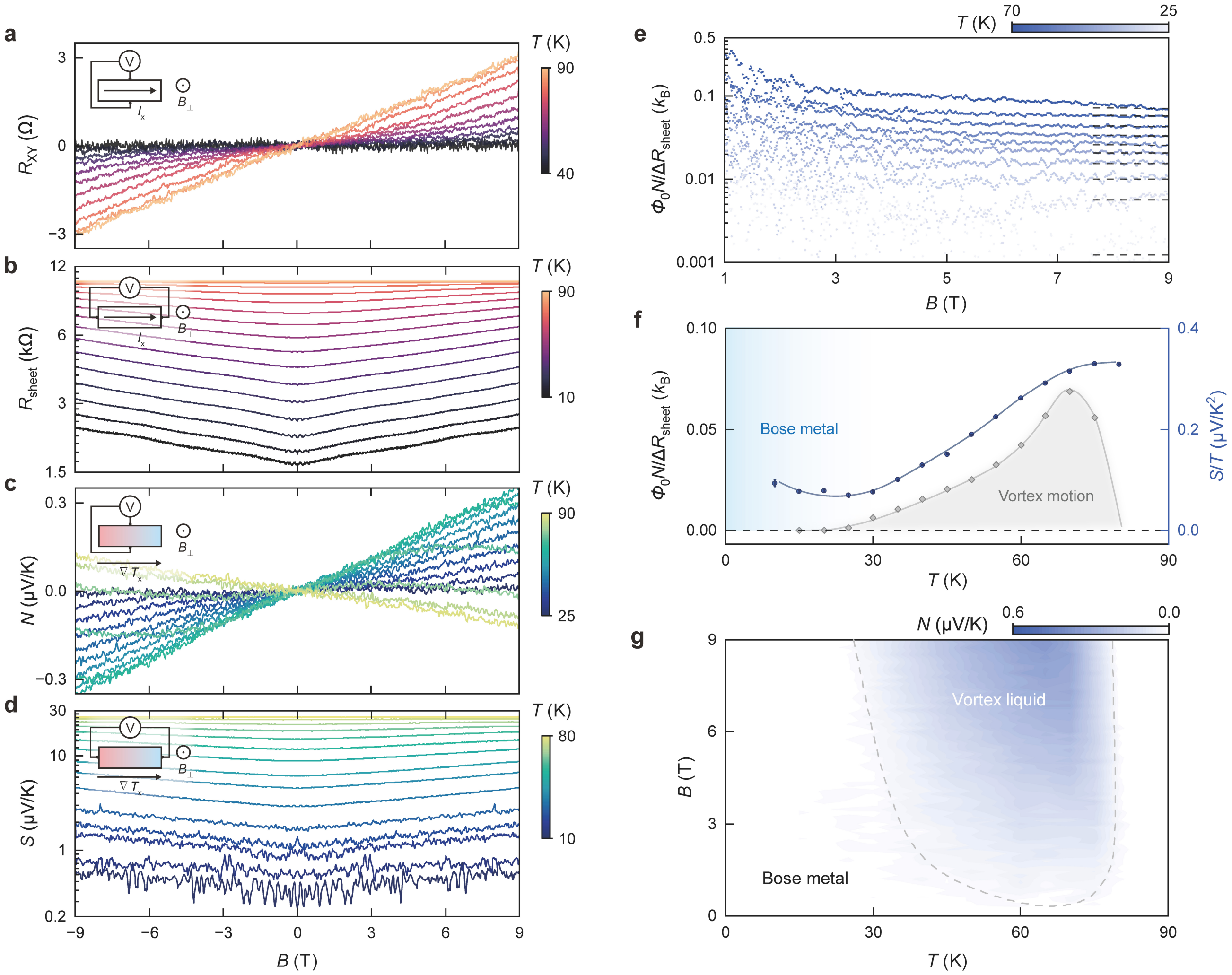

**Fig. 2. Breakdown of vortex transport scaling in sample AM. a-d**, Magnetic field dependence of the Hall resistance (**a**) $R_{\mathrm{xy}}(B)$, (**b**) sheet resistancce $R_{\mathrm{sheet}}(B)$, (**c**) Nernst signal $N(B)$, (**d**) Seebeck signal $S(B)$, at the indicated temperatures. **e,** Field dependence of the ratio $\Phi_0 N / \Delta R_{\mathrm{sheet}}$, expressed in units of the Boltzmann constant $k_B$. **f,** Grey and blue symbols connected by lines show the temperature dependence of $\Phi_0 N / \Delta R_{\mathrm{sheet}}$ at $B$=9 T and $S/T$ at $B$=0 T, respectively, averaged over repeated measurements. Error bars indicate the standard deviation for $S/T$ ; those for $\Phi_0 N / \Delta R_{\mathrm{sheet}}$ are negligible. **g,** Contour map of the Nernst signal across the $B$-$T$ parameter space. The grey dashed line denotes the $N < 10$ nV/K, values below this threshold define the Nernst collapse regime.

The contour map in Fig. 2g separates two primary regimes in $B$-$T$ phase diagram. At high temperatures, a vortex liquid produces both the Nernst signal and magnetoresistance[18]. At low temperature, resistance survives while Nernst signal falls below experimental resolution. This disappearance of the Nernst signal therefore indicates that superconducting fluctuations in the Bose metal are fundamentally different from the phase fluctuations associated with vortex motion or amplitude fluctuations. Additional experimental evidence against vortex motion in Bose metal is provided in the Supplementary Information.

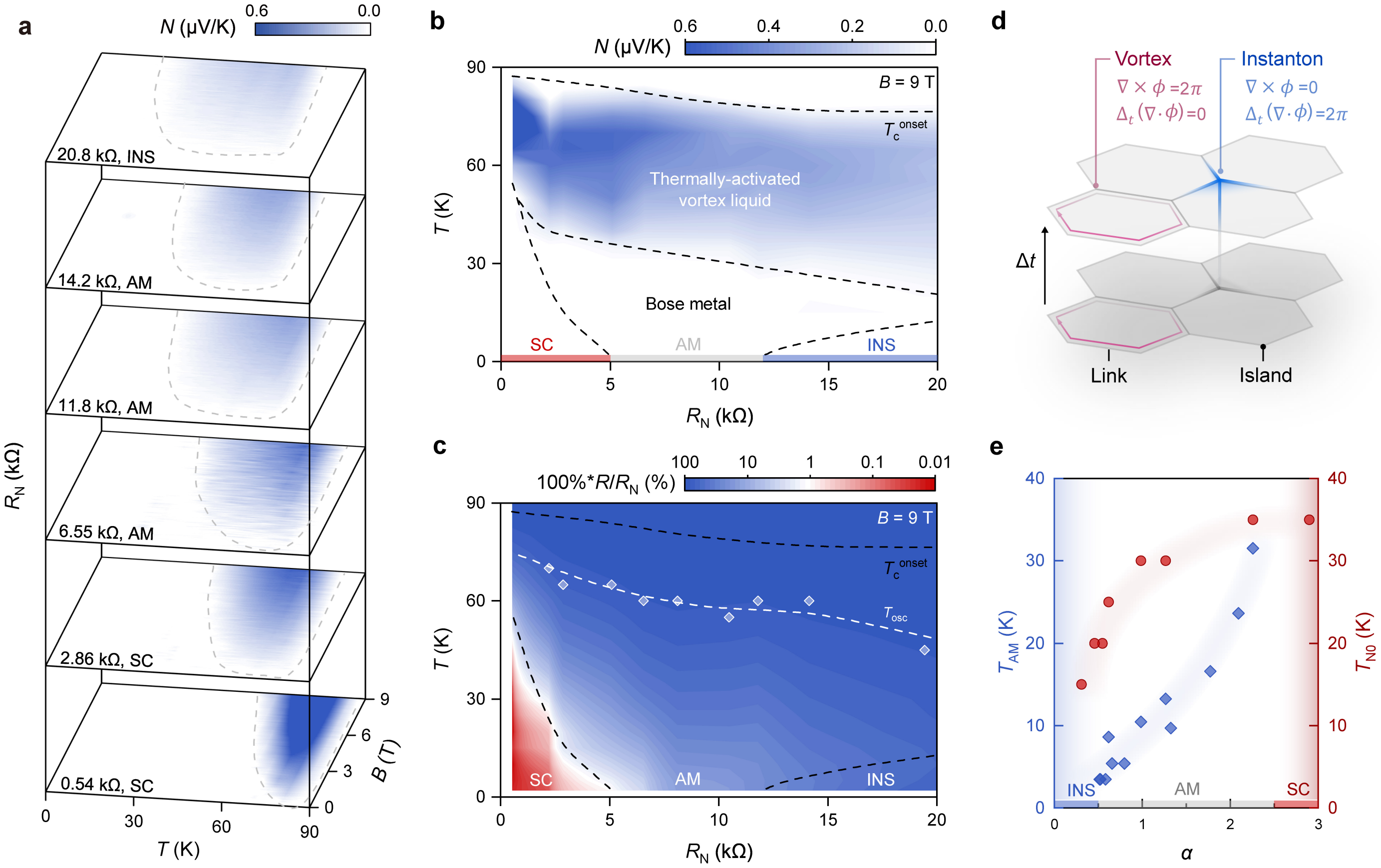

**Fig. 3. $R_N$-dependent Bose-metal phase diagram.** **a**, Nernst signal $N(T,B)$ for samples spanning the indicated normal-state resistance $R_N$. The grey dashed line trace the Nernst collapse boundaries ($N$< 10 nV/K). **b**, **c**, Nernst signal $N$ (**b**) and normalized resistance $R/R_N$ (**c**) in the $R_N$-$T$ plane at $B$=9 T. The white diamond in **c** denotes the onset of $h/2e$ magnetoresistance oscillation. **d**, Schematic of topological defects. Grey mesh represents the Josephson junction array (nodes: superconducting islands; lines: weak links). The instanton is a temporal phase-slip that has zero-vorticity but finite divergence. The vortex is a spatial phase winding that is local in time. **e**, Onset temperatures of the anomalous metal ($T_{AM}$, blue diamonds) and Nernst collapse ($T_{N0}$, red circles) versus the dissipation strength $\alpha = R_Q/R_N$. $T_{AM}$ is defined at $B$=0 T by $(R - R_{T=2K})/(R_N - R_{T=2K})$ < 1%. $T_{N0}$ is defined at $B$=3 T by $N$ < 10 nV/K.

## Normal-state resistance tunes the Bose metal

To track the evolution of the Bose metal with the normal-state resistance $R_N$, we constructed $B$-$T$ phase diagrams for each $R_N$ (Fig. 3a). Increasing $R_N$ suppresses both the magnitude and temperature range of the finite Nernst response. In Fig. 3b-3c, we summarize our observations by plotting the Nernst signal (Fig. 3b) and normalized resistance (Fig. 3c) on a color scale in the $R_N$-$T$ plane. These maps reveal a distinct superconductor-anomalous metal-insulator quantum phase transition; notably, the boundaries separating these states are only weakly field dependent (Supplementary Fig. S7). At high temperature, the coexistence of finite Nernst signal and resistance identify a thermally-activated vortex liquid. On cooling, however, the Nernst signal drops below the detection threshold $T_{N0}$. Crucially, this collapse temperature ($T_{N0}$) lies below $T_{osc}$, the onset temperature for $h/2e$ magnetoresistance oscillation (Fig. 3c) throughout the relevant part of the phase diagram, demonstrating that charge-2e transport persists in Bose metals after the Nernst response collapses.

## Discussion

Previous studies have typically inferred the low-energy excitations near the superconductor–insulator transition by comparing the longitudinal resistance with a single transverse response, most commonly the Hall[4-6] or Nernst signal[25, 27-33]. Such pairwise comparisons are underconstrained. Here we instead test a single microscopic picture against the full electrical and thermoelectric response, $R_{\mathrm{xx}}$, $R_{\mathrm{xy}}$, $S$ and $N$. This combined response matrix places a substantially stronger constraint on the low-energy excitations responsible for Bose metal transport.

Several independent observations exclude mobile vortices as the dominant source of the low-temperature resistance (see Supplementary information). At zero field, the nonlinear I-V characteristics are inconsistent with a conventional Berezinskii–Kosterlitz–Thouless (BKT) transition: although nonlinearity develops on cooling, the exponent $a$ in $V \propto I^a$ remains below the BKT criterion ($a = 3$) down to the lowest measured temperature. This absence of the expected BKT transition shows that conventional thermal vortex-antivortex unbinding cannot account for the low-temperature resistive state[34, 35]. At low magnetic field ($B < 1\ \mathrm{T}$), the temperature dependence of the $h/2e$ magnetoresistance oscillations cannot be reproduced by thermally-activated vortex model[36]. The strong deviation occurs at low temperatures, where thermally activated vortex motion should become exponentially suppressed. At magnetic fields up to 9 T, the characteristic vortex scaling between the Nernst signal and magnetoresistance breaks down upon cooling into the Bose metal. Together, these observations rule out mobile vortex-dominated transport over a broad magnetic-field range (Supplementary Fig. S7).

Although a vanishing Hall response has previously been associated with emergent particle-hole symmetry in Bose metals[3, 4, 6], neither zero Hall response nor particle-hole symmetry requires the Nernst signal to vanish. Hall and Nernst are governed by different transport coefficients: the Hall effect probes the transverse electrical conductivity $\sigma_{xy}$, whereas the Nernst response, $N = (\alpha_{xy}\sigma_{xx} - \alpha_{xx}\sigma_{xy})/({\sigma_{xy}}^2 + {\sigma_{xx}}^2)$, additionally depends on the transverse thermoelectric coefficient $\alpha_{xy}$. Thus, even when $\sigma_{xy} = 0$, a finite $\alpha_{xy}$ can produce a Nernst response in a resistive state. Consistent with this distinction, the Nernst signal persists to temperatures approximately 10 K below the disappearance of the Hall signal (Supplementary Fig. S4). Even particle-hole symmetry, which imposes stronger constraints than zero Hall response alone, need not eliminate $\alpha_{xy}$, as explicitly shown in the case of Gaussian superconducting fluctuations[37]. The Nernst collapse therefore provides an independent constraint on the low-energy transport mechanism.

The finite longitudinal Seebeck signal provides a complementary constraint. Although the Hall and Nernst responses vanish, a finite Seebeck signal persists into the low-temperature regime (Fig. 2d, Fig. 2f and Supplementary Fig. S5). This coexistence rules out exact particle-hole symmetry as a common explanation for the vanishing transverse responses. A natural explanation emerges from local temporal phase slips, namely the instanton[2, 3, 12]. An instanton disorders phase coherence in time, generating a voltage pulse through the Josephson relation (Fig. 3d). Positive and negative phase slips produce voltage pulses of opposite signs; under a thermal gradient, unequal thermoelectric weights of these events could therefore generate a finite longitudinal Seebeck response. However, unlike mobile vortices (Fig. 3d), instantons carry no vorticity and therefore do not produce the Lorentz force-driven transverse transport characteristic of vortex motion, naturally accounting for the suppressed Hall and Nernst responses.

The quantum XY model with integrated fermion currents (dissipative quantum XY model) provides a natural theoretical framework for such excitations[2, 38-40]. Its dissipative action describes the coupling of superconducting phase fluctuations to an dissipative environment, with vortices and instantons forming distinct spatial and temporal topological sectors. The effective dissipation strength $\alpha = R_{\mathrm{Q}}/R_{\mathrm{N}}$ controls the unbinding and proliferation of instantons and the associated loss of temporal phase coherence (Fig. 3e). However, in the absence of quenched disorder, the quantum critical fluctuations associated with instantons are confined primarily to the vicinity of a phase boundary, insufficient to account for the extended Bose metal regime. Spatial disorder in the Josephson couplings can couple local instanton events to current relaxation, providing a mechanism for finite resistance. A complete theoretical description should therefore explain the extended Bose metal phase and its residual resistance as functions of dissipation strength and disorder[41], the coexistence of finite longitudinal response ($R_{\mathrm{xx}}$, $S$) with vanishing transverse response ($R_{\mathrm{xy}}$, $N$) and critical dynamics across the superconductor-anomalous metal-insulator transition.

Taken together, these measurements provide an experimentally accessible route to distinguish temporal phase decoherence from conventional vortex dynamics in phase-fluctuating superconducting states. Extending this approach to other quantum-critical superconductors may clarify several unresolved issues involving incoherent Cooper pairs in the pseudogap[2, 38, 39, 42-44] and phase stiffness-limited high-$T_{\mathrm{c}}$ superconductivity[45]. More broadly, engineering coupled dissipative environments may also offer a route to enhancing coherence in superconducting qubits[1], reducing dark counts in superconducting single-photon detectors, and advancing concepts of superconducting electronics[46, 47].

## Acknowledgments

We gratefully acknowledge the support from the National Natural Science Foundation of China (Grants No. U22A20132, 52502332, 12634001, 12374037, and 12474039), the National Key Research and Development Program of China (Grants No. 2024YFA1209300 and 2024YFA1409001), the Scientific Research Innovation Capability Support Project for Young Faculty (Grant No. SRICSPYFZY2025084), Natural Science Foundation of Sichuan Province (Grant No. 2026NSFSCZY0021), Sichuan Provincial Science and Technology Department Grant (Grant No. 2025ZYD0001), the Postdoctoral Fellowship Program and China Postdoctoral Science Foundation (Grants No. 2024M760347 and BX20250314), the Sichuan Province Innovative Talent Funding Project for Postdoctoral Fellows, and the Fundamental Research Funds for the Central Universities (Grant No. ZYGX2025TS003).

## Data Availability Statement

The data that support the findings of this study are openly available.

## Author contributions

D.Q., C.Y., J.D. and H.L. supervised the project. D.Q. and Y.Y. fabricated the samples with the help of P.L., H.M., Y.L., and Y.W.. D.Q. and Q.F. designed the theromoelectricity measurements with the help of J.D.. D.Q. performed the electric transport and thermoelectricity measurements and collected data. D.Q. and H.L. analyzed the data with contributions from C.M.V., C.Y., T.Z., Y.G., and Y.L. participated in discussions. D.Q., C.Y., J.D. and H.L. wrote the manuscript with the comments from C.M.V., and Y.L..

## Competing interests

The authors declare no competing interests.

# Methods

## Device fabrication

15-nm-thick high-$T_c$ $YBa_2Cu_3O_{7-\sigma}$ (YBCO) superconducting films were epitaxially grown on (001)-oriented substrate Yttria-stabilized zirconia (YSZ) in a d.c. magnetron sputtering system using an argon/oxygen (ratio 2:1) mixture under a working pressure of 30 Pa at $T \approx 700℃$, with a growth rate of 0.8 nm $min^{-1}$. The oxygen stoichiometry ($\sigma \approx 0.1$, $p \approx 0.16$) was determined by comparing the transport and $T_c$ of our sample with previously reported YBCO films with varying doping level.

To exclude the thermoelectric signal contributed from YBCO beneath the electrode, we design a standard fabrication routine to fabricate nanopatterned YBCO device for thermoelectric measurements (Supplementary Fig. S1a). The resulting pristine YBCO device (stage V in Supplementary Fig. S1a) was characterized by a contact resistance of 10 Ω, a $T_{\mathrm{c}}^{\mathrm{onset}}$ of 87 K, and robustness against the moisture and heat treatment. To pattern hole arrays on the YBCO device, a 250-nm-thick long-range-ordered anodic aluminum oxide (AAO) template was transferred to the YBCO device[6, 7] (Supplementary Fig. S1b). Using reactive ion etching (RIE), the AAO pattern of a triangular array of holes with a 70-nm diameter and a 103-nm period was duplicated onto the YBCO devices. The etching recipe included 10 sccm $CHF_3$, 10 sccm Ar, 1 mTorr pressure, 150 W RF power, and 1000 W inductively coupled plasma. After the dry etching process, we protected the sample from degradation by using ALD to grow a 10-nm-thick aluminum oxide film around the hole sidewalls. The resulting nanopatterned YBCO device is robust against moisture and heat treatment. The contact resistance and $T_{\mathrm{c}}^{\mathrm{onset}}$ are nearly unchanged during the nanopatterning process, which is crucial for investigating intrinsic physical properties of nanopatterned samples.

## Electrical transport measurements

Electrical transport and thermoelectric measurements were performed on the same devices using a custom-made insert probe compatible with a commercial Physical Property Measurement System (PPMS, Quantum Design) with a magnetic field of up to 9 T. The in-plane resistance, magnetoresistance, and Hall effect were measured using a standard four-probe lock-in technique. To avoid possible Joule heating and current-induced vortex proliferation, the applied current was maintained within the Ohmic regime, typically at 1 μA. For Hall measurements, the current was applied within the *ab*-plane, and the magnetic field was applied along the *c*-axis. The measured resistance was symmetrized to extract the Hall resistance using the formula $R_{\mathrm{XY}} = [R_{\mathrm{XY,raw}}(B) - R_{\mathrm{XY,raw}}(-B)]/2$.

## Normal resistance-tuned superconductor-insulator transition

Our study employed optimally-doped YBCO films that were nanopatterned using RIE through an AAO mask with a triangular hole array[6, 7] (Supplementary Fig. S2a). Increasing the etching dose increased the normal-state sheet resistance $R_{\mathrm{N}}$ by inducing greater sidewall damage, thereby increasing the inter-island link resistance (Supplementary Fig. S2b). Crucially, this process engineers a controllable dissipative environment for Cooper pair tunneling between the islands, where the link resistance dictates the dissipation strength $\alpha = R_{\mathrm{Q}}/R_{\mathrm{N}}$. Consequently, we produced a series of nanopatterned samples spanning a range of $R_{\mathrm{N}}$ while keeping the $T_{\mathrm{c}}^{\mathrm{onset}}$ (the temperature at which Cooper pairs form) unchanged. Supplementary Fig. S2c shows the temperature-dependent sheet resistance $R_{\mathrm{sheet}}(T)$ for this sample series. Increasing $R_{\mathrm{N}}$ drives a superconductor-anomalous metal-insulator quantum phase transition. The nanopatterned YBCO devices exhibit three ground states: the superconducting state (SC) in which $R_{\mathrm{sheet}}$ vanishes at a finite temperature; the anomalous metallic state (AM) in which $R_{\mathrm{sheet}}$ remains finite at $T$=2 K (Supplementary Fig. S2f); and insulating state (INS), in which $R_{\mathrm{sheet}}$ diverges as temperature approaches zero.

The hexagonal hole arrays also enabled magnetoresistance oscillation measurements to determine the effective charge of the carriers. Supplementary Fig. S2d shows the magnetoresistance $\Delta R_{\mathrm{sheet}}(B) = R_{\mathrm{sheet}} - R_{\mathrm{sheet},B=0}$ of a representative sample, AM. Below the $T_{\mathrm{osc}}$=60 K, magnetoresistance oscillates with a constant period $B_0 \approx 0.225$ T. This period corresponds to one superconducting flux quantum, $h/2e$, per unit cell of the array (area S=9200 $nm^2$). These $h/2e$ oscillations directly rule out fermionic degree of freedom as the charge carriers in nanopatterned YBCO films[6, 22]. The non-fermionic nature of the transport is further evidenced by a vanishing Hall effect at low temperatures. Supplementary Fig. S2e shows the temperature dependence of the Hall coefficient ($R_{\mathrm{H}} = R_{\mathrm{xy}}/B$) for a representative device (AM) measured at $B$=3 T. $R_{\mathrm{H}}$ vanishes at $T$=40 K, while $R_{\mathrm{sheet}}$ remains finite. In contrast, $R_{\mathrm{H}}$ and $R_{\mathrm{sheet}}$ decrease to zero at the same temperature in pristine YBCO film[21].

## Thermometer calibrations and Nernst measurements

Nernst measurements require a thermal gradient across the sample and a voltage signal readout probe. For on-chip thermoelectric measurements, the thermal gradient is supplied by the substrate rather than the film. Therefore, the nanohole arrays fabricated on the YBCO films do not influence the applied thermal gradient. To ensure the formation of a temperature gradient without causing significant device temperature drift, we selected YSZ as the substrate due to its low thermal conductivity (1 W/K·m) compared to the $SrTiO_3$ (20 W/ K·m) used in our prior work[48, 49].

Supplementary Fig. S3a illustrates the measurement setup for thermometer calibrations. The microheater is a thin wandering metallic microstrip with a low-temperature resistance $R_{\mathrm{h}}$ of 0.5 kΩ after nanopatterning (Supplementary Fig. S3b). The microheater is 600 μm-long, 10 times larger than the sample width, ensuring a homogenous thermal gradient across sample[19, 50]. For AC thermoelectric measurements, we used a homemade probe and activated the high-vacuum mode of the PPMS to minimize heat leakage through helium. An AC current $I_{\mathrm{AC}} = I_0 \sin(\omega t)$ was applied to the microheater at a frequency $\omega$ of 2–13 Hz, generating a heating power $P_{\mathrm{H}} = 0.5{I_0}^2 R_{\mathrm{h}} + 0.5{I_0}^2 R_{\mathrm{h}} \sin(2\omega t)$ according to the Joule’s law. The DC component, $P_{\mathrm{H,DC}} = 0.5{I_0}^2 R_{\mathrm{h}}$ generates a steady temperature gradient and slightly raises the device temperature; the AC component, $P_{\mathrm{H,AC}} = 0.5{I_0}^2 R_{\mathrm{h}} \sin(2\omega t)$ generates an alternating temperature gradient $\nabla T$ across the device at frequency $2\omega$.

For the thermometer calibration, we first measured the temperature-dependent resistance of two thermometers using a standard four-probe lock-in technique (Supplementary Fig. S3b). An AC current $I_{\mathrm{AC}}$ was then injected into the microheater to generate an alternating heating power. The AC heating power $P_{\mathrm{H,AC}}$ causes the thermometer temperature to oscillate between $-\Delta T$ and $+\Delta T$ at frequency of $2\omega$ with a phase delay of $\pi/2$. To measure the alternating resistance variation, a DC current of $I_{\mathrm{DC}}$=100 μA was injected into the thermometers, producing a voltage drop $V = I_{\mathrm{DC}} R_{\mathrm{Th}}(T)$, where $R_{\mathrm{Th}}$ is the thermometer resistance. As the thermometer temperature oscillates, the AC component of the voltage drop is $V_{\mathrm{AC}} = I_{\mathrm{DC}} \Delta R_{\mathrm{Th}}(T)$. The local temperature variation at the hot and cold thermometers was calculated as $\Delta T = \Delta R_{\mathrm{Th}}/(dR_{\mathrm{Th}}/dT)$, where the $dR_{\mathrm{Th}}/dT$ is the temperature derivative of the thermometer resistance. The alternating temperature gradient across the sample was calculated as $\nabla T = (\Delta T_{\mathrm{Hot}} - \Delta T_{\mathrm{Cold}})/L$, where the $L$ is the distance between two thermometers. Supplementary Fig. S3c shows the measured $\nabla T$ at different heating power at $T$=70K and $f$=3.777Hz. The linear relation between $\nabla T$ and $P_{\mathrm{H,AC}}$ indicates negligible heat leakage in the measurement setup. Supplementary Fig. S3d shows the measured $\nabla T$ at different frequency at $T$=70K and $P_{\mathrm{H,AC}}$=1000 μW. The constant $\nabla T$ across frequencies from 2 to 13 Hz indicates that heat transport in the substrate is synchronized with $P_{\mathrm{H,AC}}$.

For Nernst measurements on nanopatterned YBCO, we selected a suitable heating power $P_{\mathrm{H,AC}}$=500 μW and frequency $f$=8.777 Hz within the linear-response regime to optimize the signal-to-noise ratio. This resulted in a temperature gradient $\nabla T$=4.5 K/mm. The transverse thermoelectric voltage $V_{\mathrm{N}}$ was recorded using an SR830 lock-in amplifier. The raw Nernst signal $N$ was calculated by $N_{\mathrm{raw}} = V_{\mathrm{N}}/W \cdot \nabla T$, where $W$ = 56 μm is the distance between the two transverse contacts. Then we obtain the Nernst signal $N(B)$ by anti-symmetrizing the raw data, $N(B) = [N_{\mathrm{raw}}(B) - N_{\mathrm{raw}}(-B)]/2$. Nine distinct samples (shown in Supplementary Fig. S2c) were fabricated and measured to construct the Nernst phase diagram presented in the Fig. 3b.

## Examination of vanishing Nernst signal in Bose metal

Since the measured Nernst voltage $V_{\mathrm{N}}$ is proportional to the applied temperature gradient $\nabla T$, we measure the Nernst signal at different $\nabla T$ values to demonstrate that the zero Nernst signal in the Bose metal regime is not due to limited experimental resolution. As shown in Supplementary Fig. S3e, the Nernst signal remains nearly zero when the amplitude of $V_{\mathrm{N}}$ is increased by a factor of 3. It indicates that the vanishing Nernst effect in Bose metals is an intrinsic physical phenomenon, rather than an artifact of limited experimental resolution.

We also perform the DC Nernst measurement to reproduce the vanishing Nernst signal in another device. The DC measurement set-up is shown in Supplementary Fig. S3f. A DC current is injected into a thin-film resistor to produce a steady temperature gradient across the sample, and the voltage is measured using a Keithley 2182 nanovoltmeter. This configuration is widely used and well-established[24]. Compared to AC measurements, the DC method produces a more homogeneous thermal gradient but requires a longer relaxation time to achieve comparable signal resolution. Additionally, the DC sample ($200 \times 200\ \mu m^2$) is larger than the AC sample ($30 \times 56\ \mu m^2$). Supplementary Fig. S3g shows that the Nernst signal of an anomalous metallic state sample vanishes below 25 K in the DC measurements. The consistency between DC and AC measurements confirms the reproducibility of the vanishing Nernst signal in Bose metals.

## Low-temperature Hall and Seebeck characterizations

To comprehensively characterize the anomalous metallic state, we performed systematic measurements of the Hall resistance ($R_{\mathrm{xy}}$) and the longitudinal Seebeck effect ($S$) across the low-temperature regime. Supplementary Fig. S4 details the temperature evolution of $R_{\mathrm{xy}}$, demonstrating that the Hall signal explicitly vanishes at a distinctly higher temperature than the Nernst signal. In our AM sample, the Hall resistance vanishes below 40 K, approximately 10 K higher than the vanishing point of the Nernst signal (Supplementary Fig. S4a-4b). We attribute this difference to different vortex viscosity under electric versus thermal drives.

Furthermore, we present the Seebeck signals for the AM and INS (Supplementary Fig. S5a, 5e). We observe the magneto-Seebeck signal $\Delta S = S(B) - S(B = 0)$ scales with the magnetoresistance ($\Delta R_{\mathrm{sheet}}$) from 80 K down to 20 K—the temperature below which the Nernst signal vanishes (Supplementary Fig. S5b, 5f). This indicates the high-temperature magneto-Seebeck signal is also generated by vortex motion. Specifically, Supplementary Fig. S5d and 5h presents the low-temperature Seebeck signal, which remains finite across various magnetic fields below the temperature where the Nernst signal strictly vanishes.

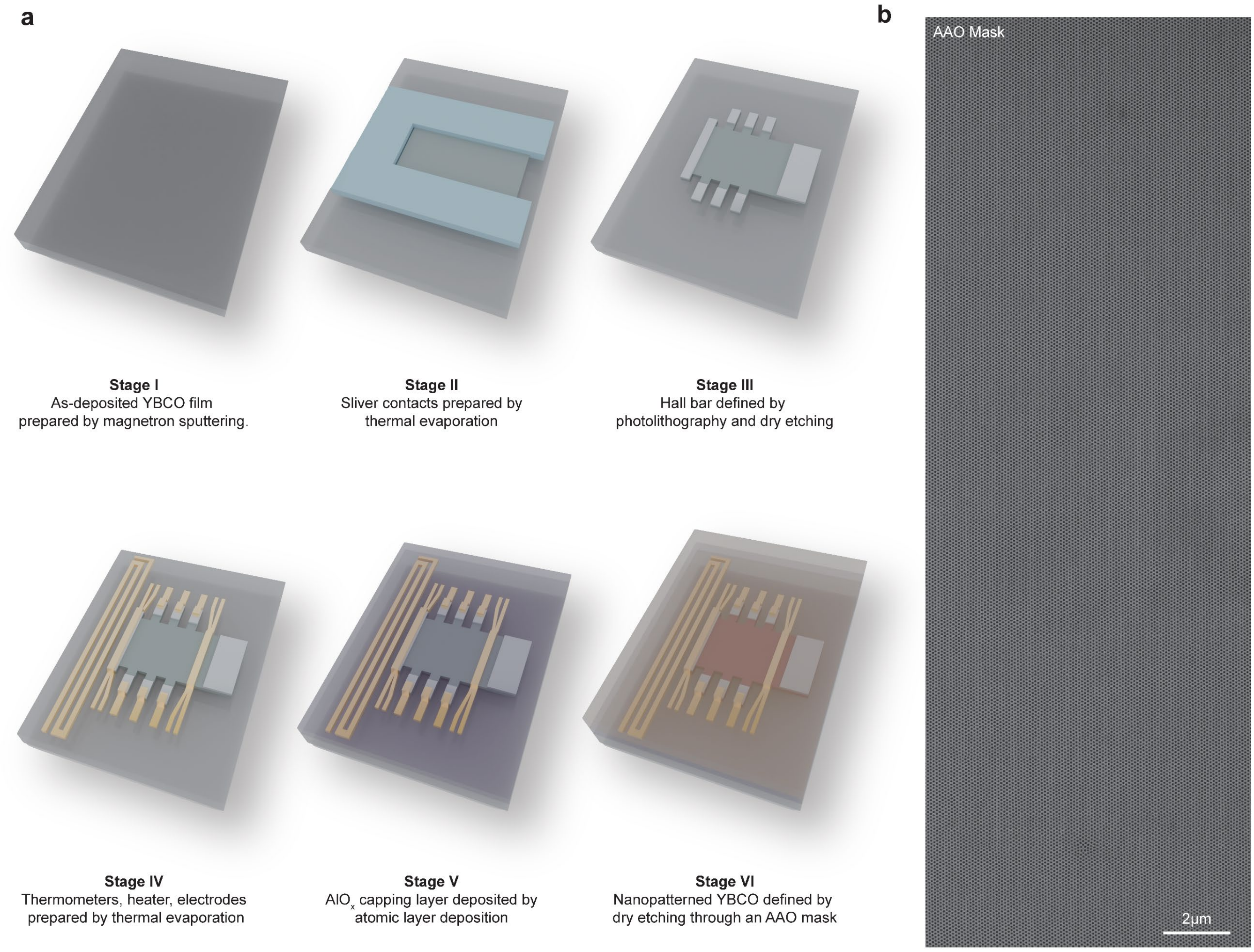

**Supplementary Fig. S1. Fabrication of the nanopatterned YBCO device. a**, Illustration of the process sequence for nanopatterned YBCO devices for the thermoelectricity measurement. Stage I: growth of a 15-nm-thick high-$T_c$ $YBa_2Cu_3O_{6.9}$ films on (001)-oriented YSZ substrate. Stage II: 40-nm-thick silver layer was thermally evaporated onto the YBCO films through a steel mask at a growth rate of 1.2 nm $min^{-1}$ to achieve low-resistance Ohmic contacts. Stage III: lithography was conducted to pattern the film into a Hall-bar shape with the silver contact on end of each bar. Stage IV: second lithography was conducted to fabricate thermometers, an on-chip heater, and to bridge the Hall bar to outside Pads. We used a low-energy Oxygen plasma to remove residue photoresist, then a 25-nm-thick gold and 10-nm-thick chromium were thermally evaporated in sequence, with a growth rate at a growth rate of 0.6 nm $min^{-1}$. The lift-off process by dipping the samples into warm acetone. Stage V: we used atomic layer deposition to grow a 5-nm-thick aluminum oxide film as a protective layer, which has low oxygen mobility[51], thereby avoiding oxygen loss in the YBCO film. Stage VI: the anodized aluminum oxide (AAO) pattern of a triangular array of holes was duplicated onto the YBCO devices via reactive ion etching. **b**, Scanning electron image (SEM) of the long-range-ordered AAO mask used for nanopatterning process. Scale bar, 2 μm

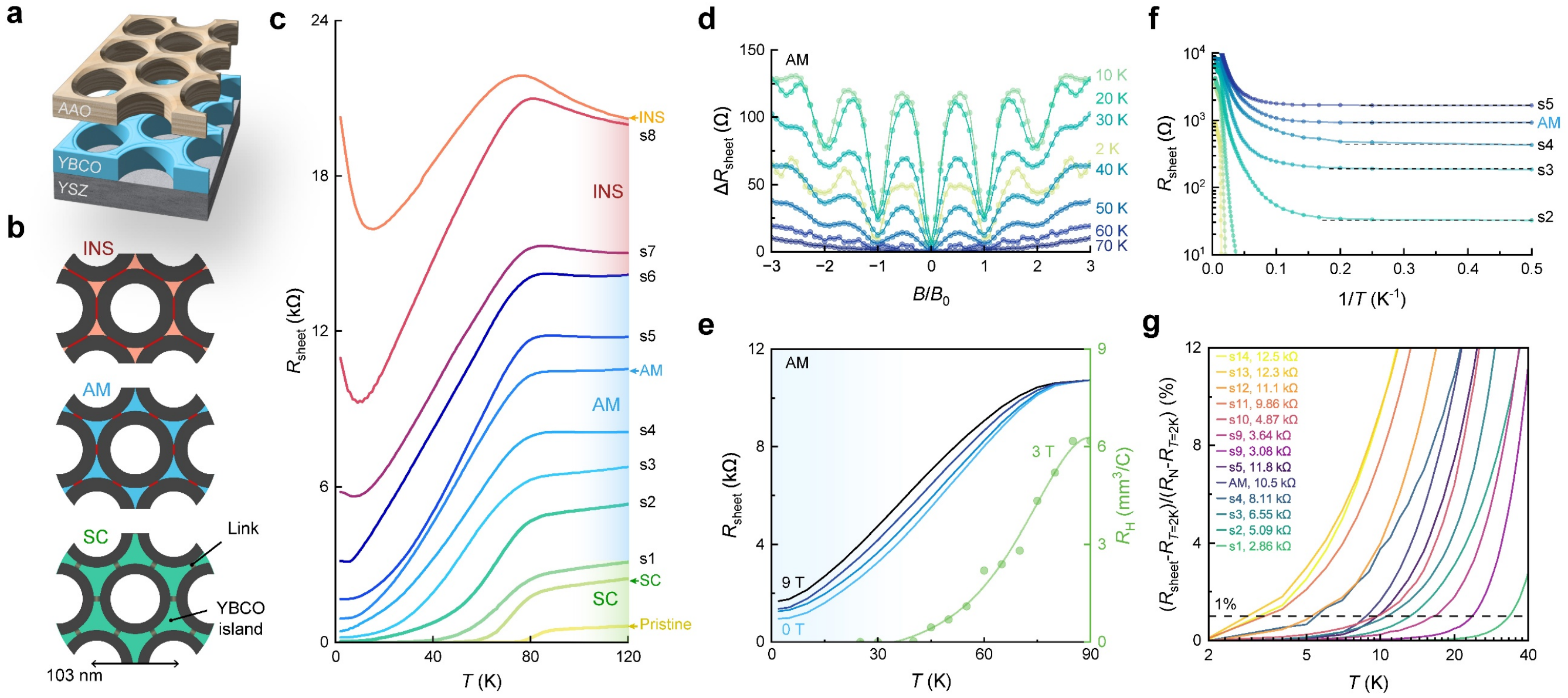

**Supplementary Fig. S2. $R_{\mathrm{N}}$-tuned superconductor-insulator transition. a**, Schematic of the nanopatterning YBCO thin films through an anodic aluminum oxide (AAO) mask. **b**, Schematic of the nanopore-modulated superconducting (SC), anomalous metallic (AM), and insulating (INS) ground state. **c**, Temperature-dependent sheet resistance, $R_{\mathrm{sheet}}(T)$, for a series of nanopatterned YBCO films with different $R_{\mathrm{N}}$ (defined as $R_{\mathrm{sheet}}$ at $T$=100 K) for thermoelectricity measurements. **d,** Low-field magnetoresistance, $\Delta R_{\mathrm{sheet}}(B)$, for sample AM as a function of magnetic field at temperatures varying in 10 K step from 80 K to 10 K and in 8 K step from 10 K to 2 K. **e,** Temperature dependence of $R_{\mathrm{sheet}}$ for sample AM measured at perpendicular magnetic field varying 3 T step from 9 T (black line) to 0 T (light blue line), alongside the Hall coefficient $R_{\mathrm{H}}$ measured at $B$=3 T (green dots). **f,** Arrhenius plot of the anomalous metallic–state samples, the black dashed lines mark the resistance saturation at low-temperature. **g,** Normalized $R_{\mathrm{sheet}}(T)$ of the anomalous metallic–state samples. To quantify the temperature at which the resistance saturates for the AM samples, we define the $T_{\mathrm{AM}}$ as the temperature when $(R - R_{\mathrm{T=2K}})/(R_{\mathrm{N}} - R_{\mathrm{T=2K}})$ drops below 1%.

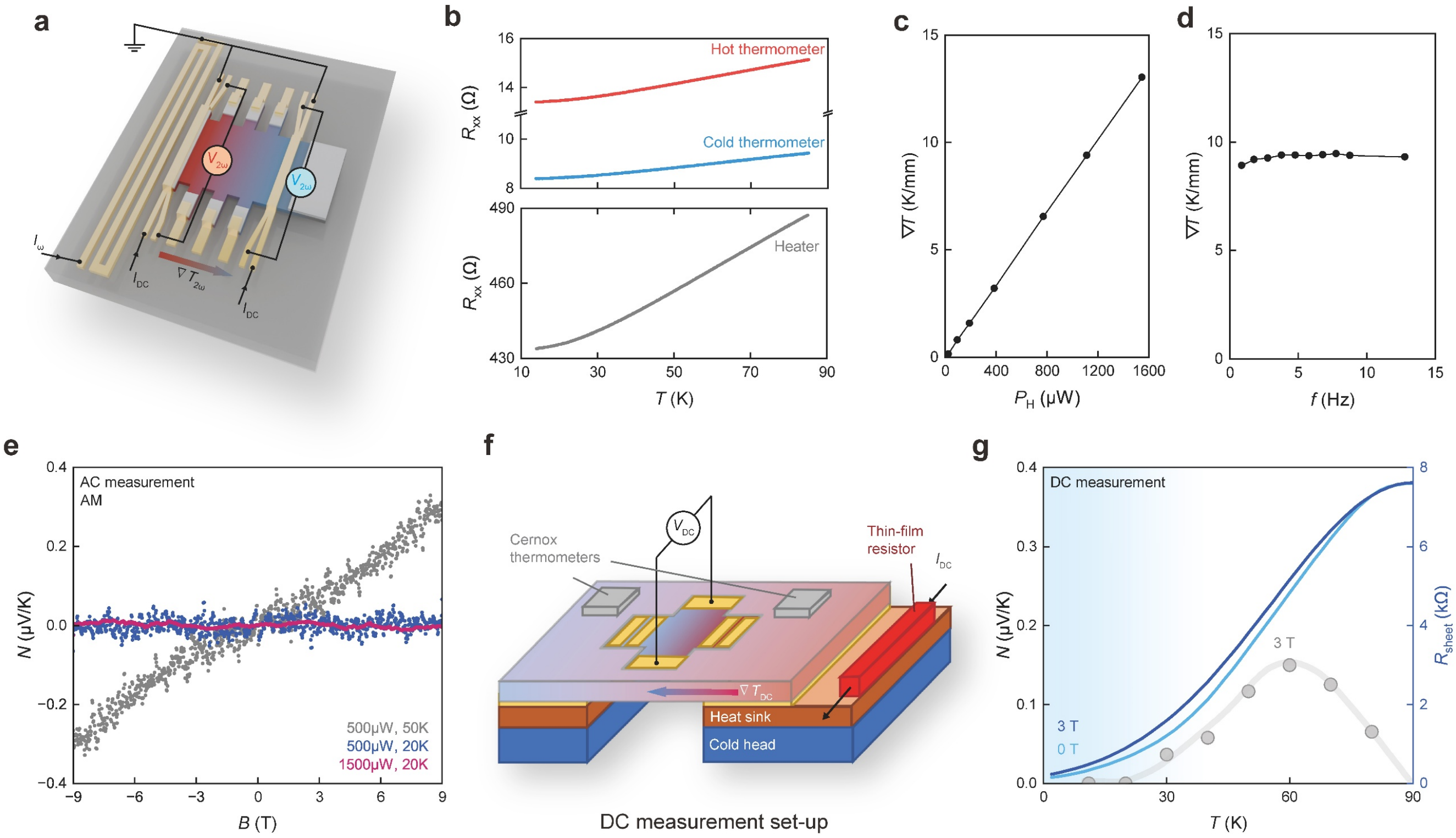

**Supplementary Fig. S3. Calibration and control measurements for the Nernst response.** **a**, Schematic for the temperature calibration in the AC measurement. **b**, Temperature dependence of the resistance for the thermometers and heater. **c**, Heating power-dependent thermal gradient. **d**, Heating frequency-dependent thermal gradient. **e**, Magnetic field dependence of Nernst signal $N(B)$ of AM. **f**, Schematic for the DC measurement of the Nernst signal. **g**, Temperature dependence of Nernst signal $N(T)$ (grey dots) and sheet resistance $R_{\text{sheet}}(T)$ for the anomalous metallic state sample. Blue solid lines show the $R_{\text{sheet}}(T)$ measured at $B$=0 T (light blue line) and 3 T (dark blue lline). Grey dots indicate $N(T)$ measured at $B$=3 T. The blue shaded area indicates the resistive state between $T_{\text{c0}}$ and $T_{\text{N0}}$ under a perpendicular magnetic field of $B$=3 T.

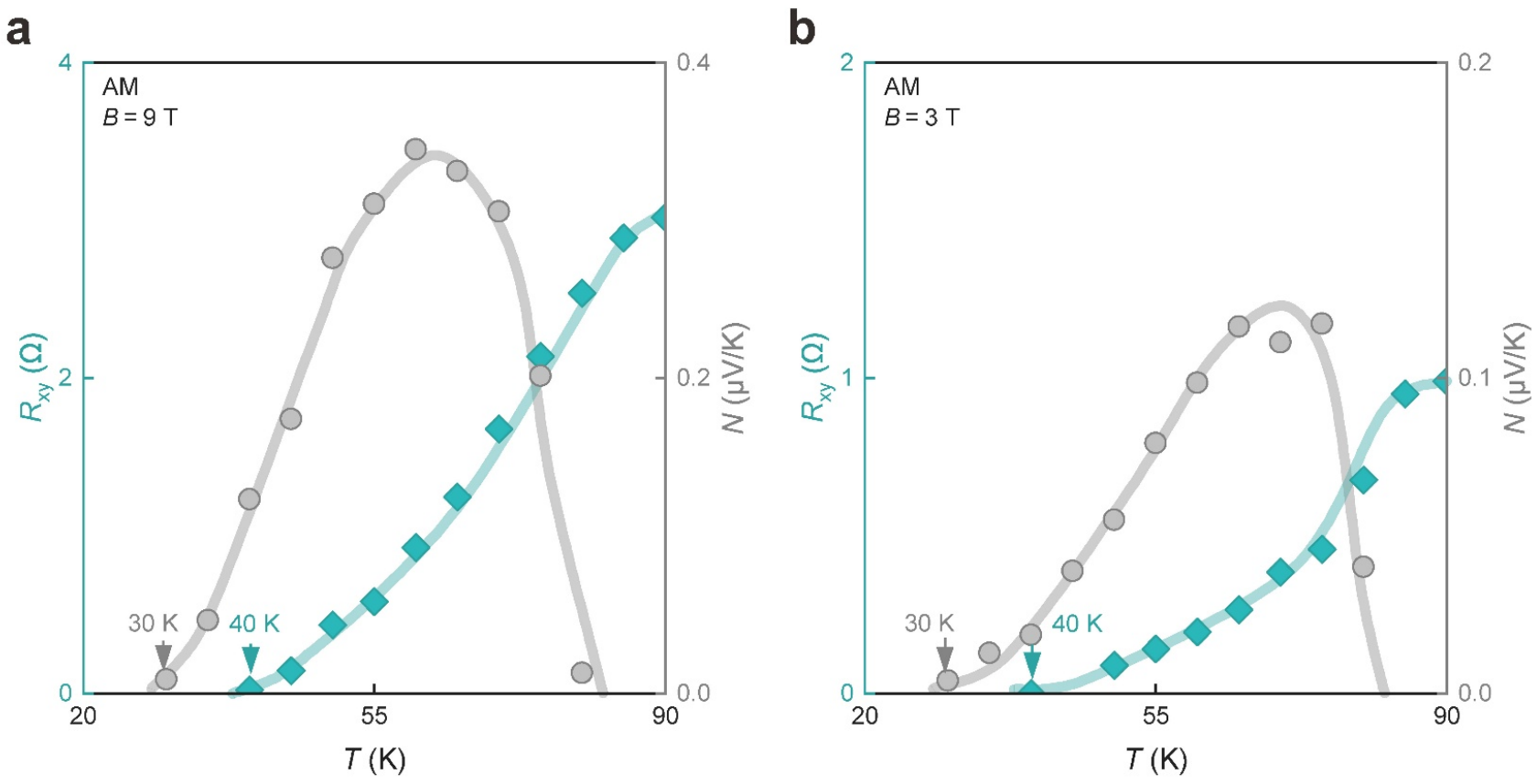

**Supplementary Fig. S4. Low-temperature Hall resistance for AM.** **a**, **b**, Temperature dependence of Nernst signal $N(T)$ and Hall resistance $R_{\mathrm{xy}}(T)$ for $B$=9 T (**a**) and 3 T (**b**). Grey dots indicate $N(T)$, green diamonds indicate $R_{\mathrm{xy}}(T)$. Grey and green arrows mark the temperature at which $N$ and $R_{\mathrm{xy}}$ vanishes.

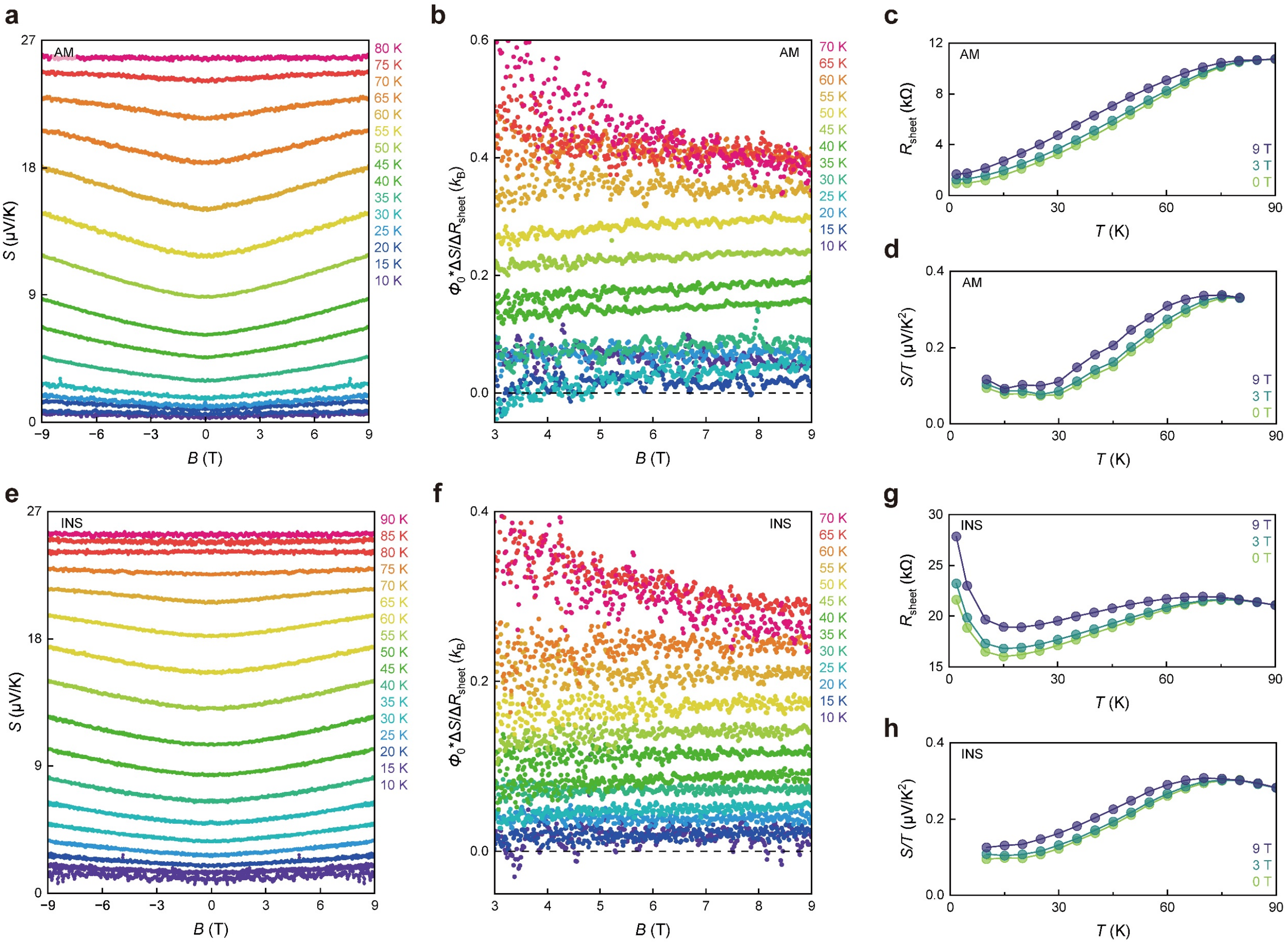

**Supplementary Fig. S5. Low-temperature Seebeck signal.** Seebeck signal $S(B)$, for sample AM (**a**) and INS (**e**) at a series of temperatures. Evolution of the ratio $\Phi_0 \Delta S / \Delta R_{\text{sheet}}$ with the magnetic field measured for AM (**b**) and INS (**f**), expressed in units of the Boltzmann constant $k_B$. Temperature dependence of sheet resistance $R_{\text{sheet}}(T)$ for AM (**c**) and INS (**g**) at $B$=9 T, 3 T and 0 T. Temperature dependence of ratio $S/T$ for AM (**d**) and INS (**h**) at $B$=9 T, 3T, 0 T.

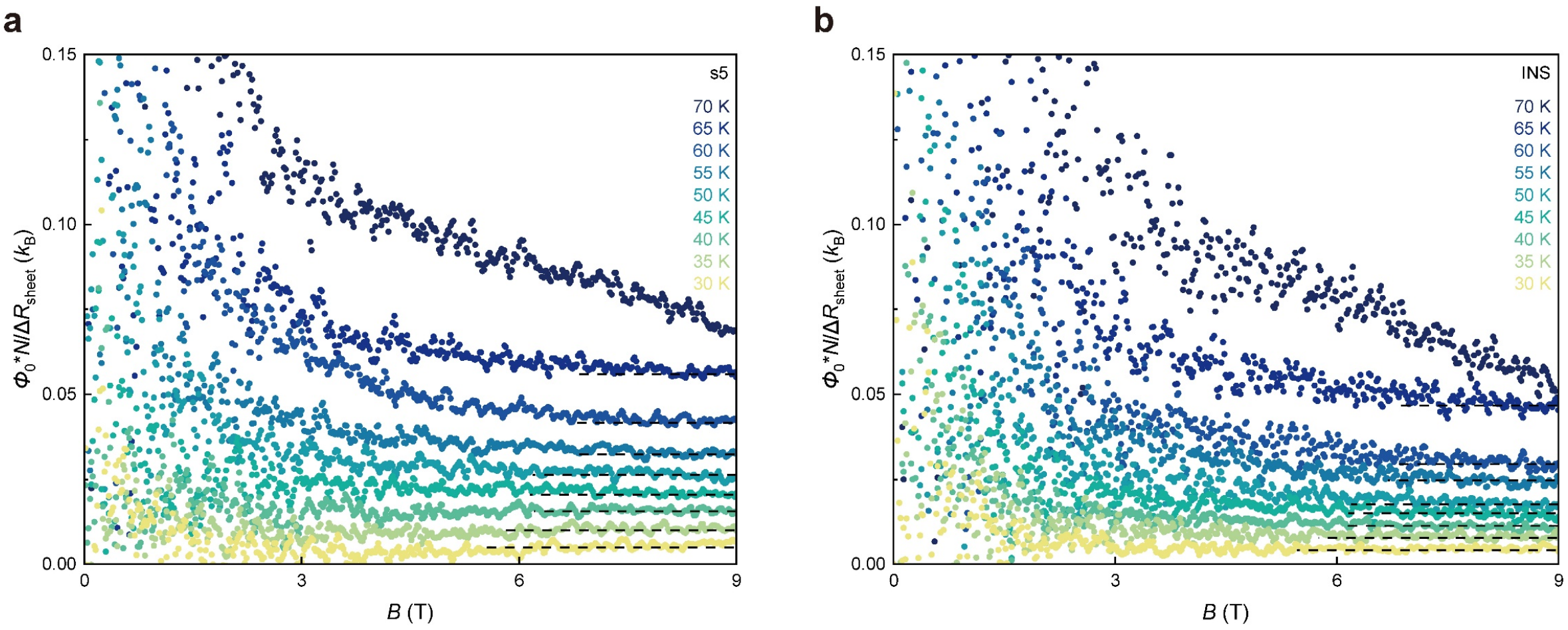

**Supplementary Fig. S6. Scaling of Nernst signal and magnetoresistance at high fields.** Evolution of the ratio $\Phi_0 N / \Delta R_{\text{sheet}}$ with the magnetic field measured for s5 (**a**) and INS (**b**), expressed in units of the Boltzmann constant $k_B$.

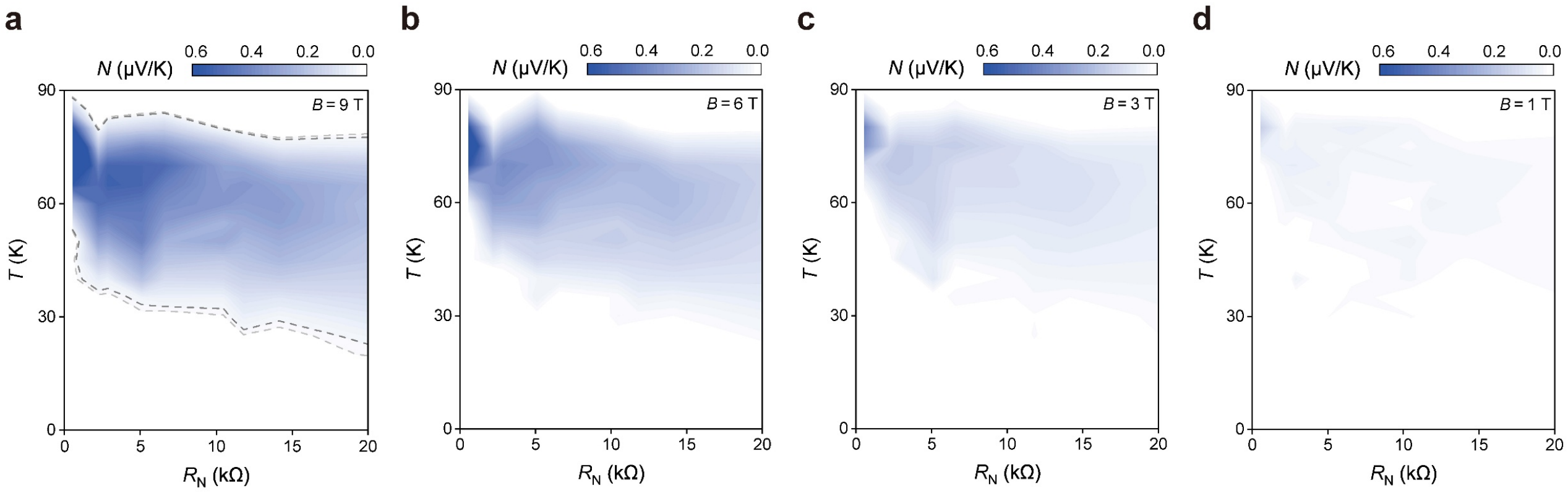

**Supplementary Fig. S7. Bose metal at different magnetic fields.** Color-scaled map of the Nernst signal, $N$, as a function of temperature $T$ and the normal state resistance $R_{\mathrm{N}}$ measured at $B$=9 T (**a**), 6 T (**b**), 3 T (**c**) and 1 T (**d**). The dark and light grey dashed lines in **a** mark the point when Nernst signal decreases below 20 and 10 nV/K, respectively. As the magnetic field decreases, the dashed line slightly shifts towards high-temperature, leaving a broad low-temperature region with $N$ below resolution across magnetic field, temperature and normal-state resistance.